\documentclass[10pt,conference]{IEEEtran}
\IEEEoverridecommandlockouts

\usepackage{subfigure}
\usepackage{colortbl}
\usepackage{bm}

\usepackage{geometry}
\usepackage{graphicx}  
\usepackage{url}       

\usepackage{amsmath}    
\allowdisplaybreaks[4]
\usepackage{cite}

\usepackage{amsfonts,amssymb}

\usepackage{stfloats}
\usepackage{empheq}
\usepackage{cases}
\usepackage{algorithm}
\usepackage{multirow}
\usepackage{algorithmic}
\usepackage{epstopdf}
\usepackage{color}
\usepackage{bigints}
\usepackage{mathtools}
\usepackage{relsize}

\usepackage[square, comma, sort&compress, numbers]{natbib}

\makeatletter
\newcommand{\vvast}{\bBigg@{3.0}}
\newcommand{\vast}{\bBigg@{4}}
\newcommand{\Vast}{\bBigg@{4.5}}
\newcommand{\VVast}{\bBigg@{5}}
\newcommand{\VVVast}{\bBigg@{5.5}}
\newcommand{\VVVVast}{\bBigg@{6}}

\makeatother

\newcommand{\ls}[1]
{\dimen0=\fontdimen6\the\font
	\lineskip=#1\dimen0
	\advance\lineskip.5\fontdimen5\the\font
	\advance\lineskip-\dimen0
	\lineskiplimit=.9\lineskip
	\baselineskip=\lineskip
	\advance\baselineskip\dimen0
	\normallineskip\lineskip
	\normallineskiplimit\lineskiplimit
	\normalbaselineskip\baselineskip
	\ignorespaces
}

\ifCLASSINFOpdf

\else

\fi

\begin{document}

	\title{\ls{1.0}{Detection-Driven CSI-AoI Effective Capacity Maximization for ISAC Systems Using FBC}}

\pagenumbering{gobble}
\author{\IEEEauthorblockN{Peina Zhao\IEEEauthorrefmark{2}, Jingqing Wang\IEEEauthorrefmark{2}, Wenchi Cheng\IEEEauthorrefmark{3}, and Liping Liang\IEEEauthorrefmark{2}}~\\[0.2cm]
		\IEEEauthorblockA{\IEEEauthorrefmark{2}School of Telecommunications Engineering\\
			 Xidian University, Xi’an, China\\
		E-mail: \{\emph{peinazhao@stu.xidian.edu.cn}, \emph{jqwangxd@xidian.edu.cn}, \emph{wccheng@xidian.edu.cn}, \emph{liangliping@xidian.edu.cn}\}}
\thanks{This work was supported in part by the National Key R$\&$D Program of China under Grant 2024YFC3016000, in part by the National Natural Science Foundation of China (No. 62341132), and in part by the Shaanxi Province Postdoctoral Research Funding Project (Grant No. 2024BSHSDZZ113).}
}

\maketitle
\begin{abstract}
Integrated sensing and communication (ISAC) supports sensing-assisted channel acquisition and data transmission within a unified framework, making it attractive for latency- and reliability-critical services. However, existing ISAC-based quality of service (QoS) frameworks typically characterize sensing or channel-state-information (CSI) quality within individual transmission blocks, without explicitly tracking the cross-block persistence of CSI. In practical systems, unsuccessful target detection can prevent CSI refresh and force subsequent transmissions to rely on outdated channel knowledge, resulting in progressively increasing channel mismatch. To address this challenge, this paper develops a detection-driven CSI age-of-information (CSI-AoI) effective capacity framework under finite blocklength coding (FBC). Specifically, the target detection probability is used to model the CSI update process and derive the CSI-AoI distribution and violation exponent. The CSI-AoI state is then mapped to an AoI-dependent channel mismatch model, which affects the effective signal-to-noise ratio, achievable rate, and FBC decoding error probability. Based on the resulting service process, we derive a rigorous Markovian CSI-AoI effective capacity expression, and then obtain a low-complexity approximation using the steady-state CSI-AoI distribution. The corresponding maximization problem is formulated under detection probability, sensing reliability and power allocation constraints. Numerical results show that target detection reliability, CSI aging, and decoding reliability jointly determine the sustainable service rate in ISAC systems.
\end{abstract}

\section{Introduction}\label{sec:intro}
\IEEEPARstart{I}{ntegrated} sensing and communication (ISAC) has emerged as a key technology for 6G wireless networks by allowing sensing and data transmission to share spectrum, hardware, and signal-processing resources~\cite{ISAC_6G1, 816_Vision}. This integration is particularly attractive for latency-critical and reliability-sensitive applications, including vehicular communications~\cite{vm_mobile}, emergency response~\cite{Sensing_Coupled_QoS_Driven_Emergency_ISAC_Framework}, and massive ultra-reliable and low-latency communications (mURLLC)~\cite{mURLLC, new_Delay_URLLC}. These applications require not only reliable short-packet transmission but also timely and accurate channel state information (CSI) for resource allocation and link adaptation. 
To this end, statistical QoS and finite-blocklength coding (FBC) techniques have therefore been incorporated into ISAC-oriented communication frameworks to characterize sustainable service under stringent latency and reliability requirements~\cite{mURLLC}, \cite{816_Statistical-QoS, new_Performance, wang_Statistical_Delay_and_Erro,816_Hybrid_Beamforming, ISAC_QoS_CSI, two_check}.

However, existing ISAC-QoS frameworks predominantly rely on static or block-wise CSI quality models~\cite{ISAC_QoS_CSI}, which implicitly assume fresh CSI at each transmission block. In practical mobile environments, this assumption no longer holds. CSI availability critically depends on successful target detection, and failed detection forces the system to reuse outdated CSI across multiple sensing-communication blocks. As a result, CSI quality becomes a time-evolving process, and its degradation is determined not only by instantaneous estimation error but also by the staleness of previously acquired CSI. This cross-block CSI aging effect fundamentally alters communication reliability and has not been explicitly captured in existing ISAC-based QoS provisioning frameworks. This indicates that CSI aging, rather than instantaneous estimation distortion, becomes the dominant factor governing QoS provisioning in ISAC systems.

To address this challenge, we model the freshness of sensing-assisted CSI through a detection-driven CSI age-of-information (CSI-AoI) process. Unlike packet-level AoI, the considered CSI-AoI measures how long the channel knowledge used for transmission has not been updated. In each sensing-communication block, successful target detection refreshes the CSI, whereas detection failure forces the BS to reuse outdated CSI. Based on this CSI-AoI process, we further derive a Markovian CSI-AoI effective capacity expression and obtain a low-complexity form using the steady-state CSI-AoI distribution. 
This modeling approach captures the coupling among sensing reliability, CSI freshness, and communication performance in a unified manner.

The rest of this paper is organized as follows. 
Section~\ref{sec:sys} presents the ISAC system model and the target detection analysis. 
Section~\ref{sec:AoI-CSI} develops the detection-driven CSI-AoI evolution, AoI-dependent CSI mismatch model, CSI-AoI effective capacity formulation under FBC. 
Section~\ref{sec:results} evaluates and analyzes the system performance of the proposed framework. 
The paper concludes with Section~\ref{sec:conclusion}.

\section{The System Models}\label{sec:sys}
\begin{figure}
    \centering
    \includegraphics[scale=0.47, trim=70pt 160pt 180pt 130pt, clip]{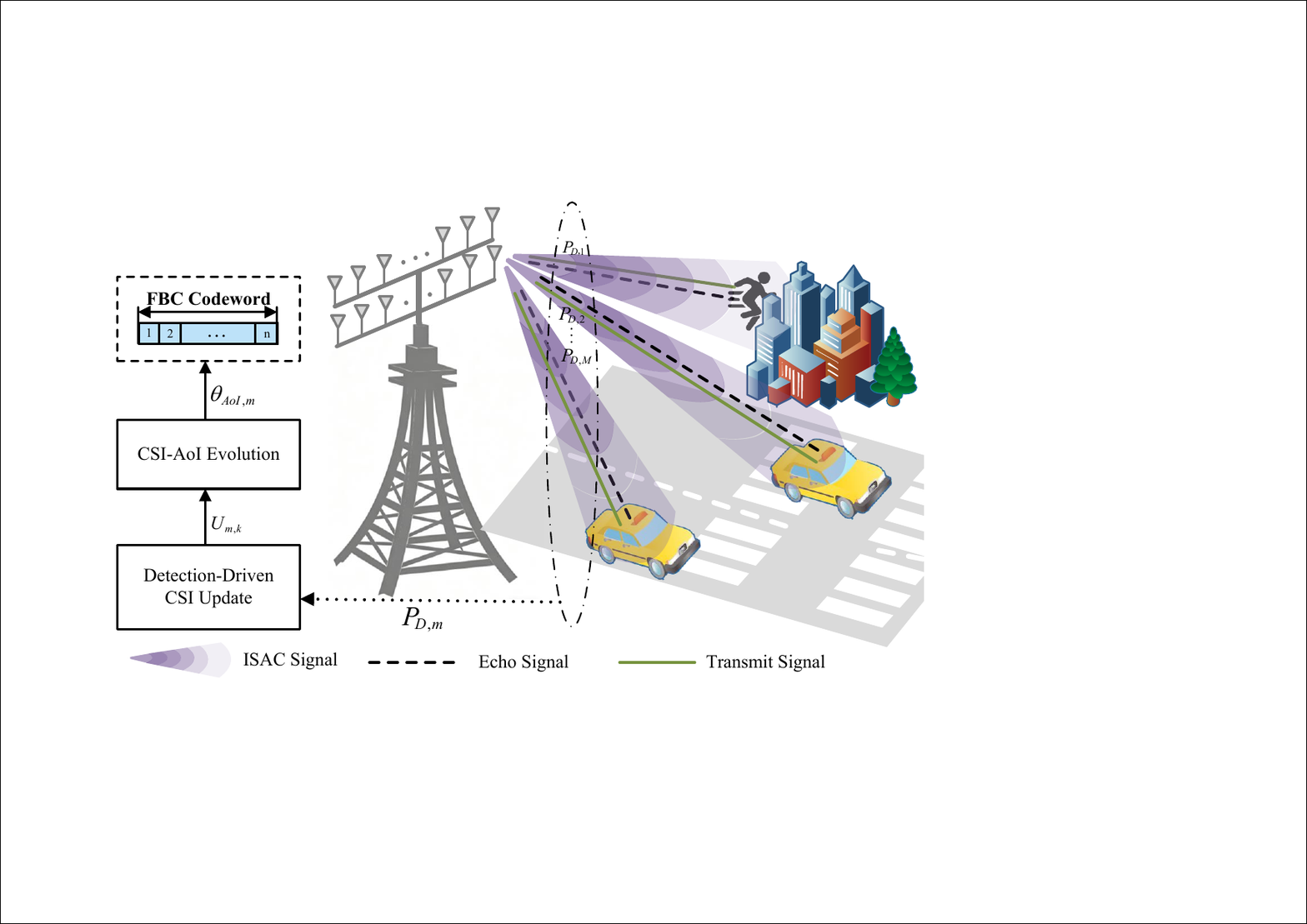}
    \caption{The ISAC wireless communication system.}
\vspace{-4pt}
\end{figure}
Fig. 1 illustrates the considered ISAC wireless network for statistical QoS provisioning in terms of AoI and decoding error rate, where the set of mobile users (MUs) is denoted by $\mathcal{M}=\{1,\ldots,M\}$. We consider an emergency vehicle equipped with $N_{t}$ transmit antennas and $N_{r}$ receive antennas, serving $M$ single-antenna mobile users. All antenna arrays are assumed to be uniform linear arrays (ULAs) with half-wavelength spacing between adjacent antenna elements. We consider a block-based ISAC framework operating over a sequence of sensing-communication blocks. Let $k \in \{1,2,\ldots\}$ denote  the sensing-communication block index. In each block, the BS simultaneously transmits radar sensing signals and communication signals to these MUs, and uses the reflected radar echo to estimate channel-related parameters for communication channel acquisition.

\subsection{Signal Matrix Model}
Assume that $P_{tot,m}$ is the total transmit power allocated to the sensing and communication functions for the $m$th MU. We introduce $\beta _{m}\left ( 0<\beta _{m}<1, m\in \mathcal{M} \right ) $ to allocate the total power $P_{tot,m}$, where $\beta _{m}P_{tot,m}$ denotes the communication signal power and $\left(1-\beta _{m}\right)P_{tot,m}$ denotes the radar sensing signal power. With $\boldsymbol{\beta}=[\beta_1,\ldots,\beta_M]^T$, the transmitted ISAC signal can be expressed as follows 
\begin{equation}
\mathbf{X}(\boldsymbol{\beta})
=
\mathbf{W}_{\mathrm c}\mathbf{P}_{\mathrm c}(\boldsymbol{\beta})\mathbf{S}_{\mathrm c}
+
\mathbf{W}_{\mathrm s}\mathbf{P}_{\mathrm s}(\boldsymbol{\beta})\mathbf{S}_{\mathrm s}.
\end{equation}
where $\mathbf{P}_{\mathrm s}(\boldsymbol{\beta})\!\!=\!\!\mathrm{diag}\left(\sqrt{(1-\beta_1)\!P_{tot,1}},\ldots,\!\sqrt{(1-\beta_M)\!P_{tot,M}}\right)$,  $\mathbf{P}_{\mathrm c}(\boldsymbol{\beta})\!=\!\mathrm{diag}\!\left(\sqrt{\beta_1 P_{tot,1}},\ldots,\sqrt{\beta_M P_{tot,M}}\right)$ are the communication and sensing power allocation matrices, respectively. Moreover, $ \mathbf{W}_{\text{c}}= \left [\mathbf{w}_{c,1},\ldots,\mathbf{w}_{c,M} \right ] \in \mathbb{C}^{N_{t} \times M}$ and \( \mathbf{W}_{\text{s}}\!\in\!\mathbb{C}^{N_{t} \times M}\) are the communication and sensing precoding matrices, respectively. Using FBC, each original message is encoded into a data packet containing $n$ symbols, i.e., \(\mathbf{S}_{\text{c}}=\left [\mathbf{s}_{c,1},\ldots,\mathbf{s}_{c,M} \right ]^T \in \mathbb{C}^{M \times n}\) and \( \mathbf{S}_{\text{s}} \in \mathbb{C}^{M \times n}\). 

Define $\mathbf H_{s}$ as the target response matrix corresponding to the propagation from the BS to the targeted MUs and back to the BS, which is expressed as follows
\begin{equation}
\mathbf H_{s}
=
\sum_{m=1}^{M}\frac{\alpha_{m}}{\sqrt{N_tN_r}}
\mathbf a_r\left(N_r,\theta_m\right)
\mathbf a_t^H\left(N_t,\psi_m\right),
\end{equation}
where $\alpha_{m}$ denotes the complex reflection coefficient associated with the $m$th MU. $\theta_{m}$ and $\psi_{m}$ denote the angle of arrival (AoA) of the echo at the BS and the angle of departure (AoD) from the BS to the $m$th MU, respectively. Moreover, the transmit and receive steering vectors are represented as follows
\begin{equation}
\mathbf{a}_{r}\left(N_{r},\theta_{m}\right)\!\!=\!\! \left[1, e^{j \pi \sin\theta_{m}}, \cdots, e^{j \pi\left(N_{r}-1\right) \sin \theta_{m}}\right]^{T},
\end{equation}
\begin{equation}
\mathbf{a}_{t}\left(N_{t},\psi _{m}\right)\!\!=\!\! \left[1, \!e^{j \pi \sin\psi _{m}}, \cdots, e^{j \pi\left(N_{t}-1\right) \sin \psi _{m}}\right]^{T}.
\end{equation}
where $(\cdot)^T$ and $(\cdot)^H$ denote the transpose and Hermitian transpose operations, respectively. Under the considered monostatic sensing architecture, $\theta_{m}=\psi_{m}$.

The downlink communication channel is assumed to experience both large-scale path loss and small-scale multipath fading. We denote  $\mathbf{h_{c,m}}\in \mathbb{C}^{1\times N_t}$ as the channel vector between the BS and the $m$th MU. Assume that the propagation link consists of one dominant line-of-sight (LoS) component and $L_m$ non-line-of-sight (NLoS) reflected components, where $L_m$ denotes the number of effective scatterers associated with the $m$th MU. Then, the channel vector can be expressed as follows
\begin{equation}
\begin{aligned}
\mathbf{h_{c,m}}\!\!=\!\!\frac{{\mathcal{P\!L}}_{m,0}}{\sqrt{N_{t}}}\mathbf{a}_{t}^H\!\left(N_{t},\phi _{m,0}\!\right)\! \!+\!\!\! \sum_{l_m=1}^{L_m}\!\!\frac{{\mathcal{P\!L}}_{m,l_m}}{\sqrt{N_{t}}}\mathbf{a}_{t}^H\!\left(\!N_{t},\phi _{m,l_m}\!\right).
\end{aligned}
\end{equation}
where $\phi_{m,0}$ denotes the AoD of the LoS path from the BS to the $m$th MU, while $\phi_{m,l_m}$ and $\mathcal{PL}_{m,l_m}$ represent the AoD and path-loss coefficient of the $l_m$th reflected path, respectively. Moreover, the dominant path parameters can be estimated through the sensing procedure and are assumed quasi-static within one sensing-update interval.

\subsection{The Target Detection QoS}
We apply the radar echo received at the BS to detect the existence of the $m$th MU in each sensing interval. Let $\tau$ denote the maximum number of delayed snapshots. Following \cite{two_check, two_check2}, the delayed and Doppler-shifted counterpart associated with the $m$th MU, denoted by $\mathbf{\widetilde{X}(\boldsymbol{\beta})}$, is rewritten as follows
\begin{equation}
\widetilde{\mathbf{X}}(\boldsymbol{\beta})
=
\left[
\mathbf{X}(\boldsymbol{\beta})\mathrm{diag}(\mathbf{d}),
\mathbf{0}_{N_t\times \tau}
\right]\mathbf{J},
\end{equation}
where $\mathrm{diag}(\mathbf d) \in \mathbb{C}^{n\times n}$ is the diagonal matrix formed from the Doppler shift vector $\mathbf d$, $\mathbf{O}\in \mathbb{R}^{N_t\times \tau}$ is a zero matrix, and $\mathbf J\in \mathbb{C}^{(n+\tau)\times (n+\tau)}$ denotes the time-domain shifting matrix corresponding to the round-trip propagation delay.

After accounting for the Doppler shift and analog combining, the received echo signal can be expressed as follows
\begin{equation}
\widetilde{\mathbf Y}
=
\mathbf V^{H}\mathbf H_s\widetilde{\mathbf X}(\boldsymbol{\beta})
+
\mathbf V^{H}\mathbf N,
\end{equation}
where $\mathbf V\!\!=\!\![\mathbf v_1,\mathbf v_2,\ldots,\mathbf v_M]\in\mathbb C^{N_r\times M}$ represents the receive matrix, with ${\mathbf v}_m\!=\!\mathbf a_r(\hat{\theta }_m)$ and $\hat{\theta}_m$ denoting the estimated direction of the $m$th MU. $\mathbf N\!\in\!\mathbb C^{N_r\times (n+\tau)}$ is the additive Gaussian noise matrix with i.i.d. $\mathcal{CN}(0,\sigma_s^2)$ entries.

We have two hypotheses for the BS’s received radar echo signal. Define $\mathcal H_{0,m}$ as the hypothesis of absence, and $\mathcal H_{1,m}$ as hypothesis of presence of the $m$th targeted MU based on $n$ radar echo symbols.
Then, the received signal denoted by $\widetilde{\mathbf y}_{s,m}$, can be expressed as follows
\begin{equation}
\widetilde{\mathbf y}_{s,m}=
\begin{cases}
\mathbf v_m^H\mathbf N, & \mathcal H_{0,m},\\[1mm]
\mathbf v_m^H\mathbf H_{s,m}\widetilde{\mathbf X}(\boldsymbol{\beta})
+\mathbf v_m^H\mathbf N, & \mathcal H_{1,m},
\end{cases}
\end{equation}
where $\mathbf H_{s,m}= \alpha_{m}\mathbf a_r\left(N_r,\theta_m\right)
\mathbf a_t^H\left(N_t,\psi_m\right)/\sqrt{N_tN_r}$ denotes the echo response matrix for the $m$th targeted MU.

We adopt an energy detector based on the combined echo, whose test statistic is given by
\begin{equation}
T_m=
\left\|\widetilde{\mathbf y}_m\right\|_2^2
\mathop{\gtrless}_{\mathcal H_{0,m}}^{\mathcal H_{1,m}}
\eta_m,
\end{equation}
where $\eta_m$ denotes the detection threshold. The test statistic distribution is expressed as follows
\begin{equation}
T_m\sim
\begin{cases}
\dfrac{\sigma_s^2}{2}\chi^2_{2(n+\tau)}, & \mathcal H_{0,m},\\[2mm]
\dfrac{\sigma_s^2}{2}\chi'^2_{2(n+\tau)}(\lambda_m), & \mathcal H_{1,m},
\end{cases}
\end{equation}
where $\lambda_m=
\frac{2}{\sigma_s^2}
\left\|
\mathbf v_m^H\mathbf H_{s,m}\widetilde{\mathbf X}(\boldsymbol{\beta})
\right\|_2^2$ is the non-centrality parameter. Therefore, the detection probability of the $m$th MU is 
\begin{equation}
P_{\mathrm D,m}(\eta_m,\beta_m)
=
Q_{n+\tau}
\left(
\sqrt{\lambda_m},
\sqrt{\frac{2\eta_m}{\sigma_s^2}}
\right).
\end{equation}
where $Q_{n+\tau}(\cdot,\cdot)$ is the generalized Marcum-$Q$ function.

\section{CSI-AoI-Dependent Finite-Blocklength Service Model}\label{sec:AoI-CSI}
\subsection{CSI-AoI Evolution}
The target detection result determines whether the sensing-assisted CSI is updated in the current sensing-communication block. Although the BS transmits the ISAC signal in each block, a new CSI is available only when the corresponding MU is present and successfully detected. Otherwise, the BS reuses the previously obtained CSI for data transmission. Therefore, the CSI update process is directly driven by the target detection probability derived in the previous subsection.

For the $m$th MU, we define a binary CSI update indicator in the $k$th sensing-communication block as follows
\begin{equation}
U_{m,k}\!=\!
\begin{cases}
1, & \text{the CSI is refreshed in block } k,\\
0, & \text{otherwise}.
\end{cases}
\end{equation}

For fixed detection threshold $\eta_m$ and
power allocation factor $\beta_m$, we consider a stationary sensing
policy over sensing-communication blocks. Thus, the probability of successful CSI update is time-invariant, which is formulated as follows
\begin{equation}
q_m
\triangleq
\Pr(U_{m,k}=1)
=
\pi_m P_{\mathrm D,m}(\eta_m,\beta_m),
\end{equation}
where $\pi_m$ denotes the probability that the $m$th MU is present in the considered sensing region.

Since a new sensing-assisted CSI sample is available only when the
$m$th MU is successfully detected, the CSI freshness is governed by the detection outcome. A successful detection refreshes the CSI, whereas a detection failure makes the BS reuse the outdated CSI.
Accordingly, we define the CSI-AoI of the $m$th MU at the beginning
of block $k$ as $Z_{m,k}\in\{1,2,\ldots\}$, which denotes the number
of blocks elapsed since the currently used CSI was last updated.
The CSI-AoI evolves as follows
\begin{equation}
Z_{m,k+1}
=
\begin{cases}
1, & U_{m,k}=1,\\
Z_{m,k}+1, & U_{m,k}=0.
\end{cases}
\end{equation}
The process $\{Z_{m,k}\}$ forms a discrete-time Markov chain driven by
the CSI update indicator $U_{m,k}$, since the next CSI-AoI state depends
on the current state and the update result in the current block. Thus, the transition probabilities are given as follows
\begin{equation}
\Pr(Z_{m,k+1}=1\mid Z_{m,k}=z)=q_m,
\end{equation}
\begin{equation}
\Pr(Z_{m,k+1}=z+1\mid Z_{m,k}=z)=1-q_m.
\end{equation}

Thus, the CSI-AoI Markov chain admits the following stationary
distribution
\begin{equation}
\Pr(Z_m=z)
=
q_m(1-q_m)^{z-1}.
\end{equation}

Let $A_m^{\mathrm{th}}$ denote the CSI-AoI threshold of the $m$th MU. The $Z_m>A_m^{\mathrm{th}}$ means that the CSI used for communication exceeds the tolerable freshness requirement. Hence, the CSI-AoI violation probability can be derived as follows
\begin{equation}
\Pr(Z_m>A_m^{\mathrm{th}})
\!\!=\!\!
\sum_{z=A_m^{\mathrm{th}}+1}^{\infty}
q_m(1-q_m)^{z-1}  \\
=
(1-q_m)^{A_m^{\mathrm{th}}},
\end{equation}
Then, Eq.~(18) can be transformed into Eq.~(19)
using Eq.~(13), with the result shown as follows
\begin{equation}
\Pr(Z_m>A_m^{\mathrm{th}})
=
\left(1-\pi_mP_{\mathrm D,m}(\eta_m,\beta_m)\right)^{A_m^{\mathrm{th}}}.
\end{equation}

The above expression shows that the CSI-AoI violation probability decays exponentially with respect to the AoI threshold. We therefore define the CSI-AoI QoS exponent of the $m$th MU through the following asymptotic decay rate
\begin{equation}
\lim_{A_m^{\mathrm{th}}\to\infty}
\frac{\log \Pr(Z_m>A_m^{\mathrm{th}})
}{A_m^{\mathrm{th}}}\triangleq
-\theta_{AoI,m}.
\end{equation}
Based on the closed-form CSI-AoI violation probability, we have
\begin{equation}
\begin{aligned}
-\theta_{AoI,m}
&=\lim_{A_m^{\mathrm{th}}\to\infty}
\frac{\log (1-\pi_mP_{\mathrm D,m}(\eta_m,\beta_m))^{A_m^{\mathrm{th}}}}{A_m^{\mathrm{th}}}  \\
&=
\log(1-\pi_mP_{\mathrm D,m}(\eta_m,\beta_m)),
\end{aligned}
\end{equation}
Thus, the CSI-AoI QoS exponent is given as follows
\begin{equation}
\theta_{AoI,m}
=
-\log(1-\pi_mP_{\mathrm D,m}(\eta_m,\beta_m)),
\end{equation}
Conversely, the required detection probability corresponding to a given CSI-AoI QoS exponent is obtained as follows
\begin{equation}
P_{\mathrm D,m}(\eta_m,\beta_m)
=
\frac{1-e^{-\theta_{AoI,m}}}{\pi_m},
\end{equation}
Then, the CSI-AoI violation probability can be rewritten as
\begin{equation}
\Pr(Z_m>A_m^{\mathrm{th}})
=
e^{-\theta_{AoI,m}A_m^{\mathrm{th}}}.
\end{equation}

This connects sensing detection to CSI freshness. Since outdated CSI causes communication channel mismatch, the following subsection characterizes sensing-assisted channel estimation under the CSI-AoI state.

\subsection{Sensing-Assisted Communication Channel Estimation}
The CSI-AoI state indicates the degree of aging of CSI. Due to channel temporal variation, outdated CSI leads to a mismatch between the actual channel and the CSI used for transmission. Hence, we establish an AoI-dependent CSI mismatch model.

We denote by 
$\mathbf H_{c}^{(k)}
\!\!=\!\!
\left[\mathbf h_{c,1}^{(k)},\ldots,\mathbf h_{c,M}^{(k)} \right]^T
\!\in \mathbb{C}^{M\times N_t}$ 
the actual communication channel matrix from the BS antenna array to all $M$ targeted MUs in block $k$. 
For the $m$th MU, let $\widehat{\mathbf h}_{c,m}^{(k)}(z_m)$ denote the latest stored CSI estimate used by the BS in block $k$, where $Z_{m,k}=z_m$ means that the CSI was last updated $z_m-1$ blocks before the current block. 
Thus, the true communication channel of the $m$th MU is modeled as follows
\begin{equation}
\mathbf h_{c,m}^{(k)}
=
\rho_m^{z_m-1}
\widehat{\mathbf h}_{c,m}^{(k)}(z)
+
\widetilde{\mathbf h}_{c,m}^{(k)}(z_m),
\end{equation}
where $0<\rho_m<1$ denotes the temporal correlation coefficient of the communication channel, and 
$\widetilde{\mathbf h}_{c,m}^{(k)}(z_m)$ is the AoI-dependent CSI mismatch caused by channel aging. 
To quantify the effect of CSI aging, we define the AoI-induced CSI
distortion of the $m$th MU under the CSI-AoI state $z_m$ as 
\begin{equation}
\begin{aligned}
\mathcal D_m(z_m)
\!&=\! \mathbb E\!
\left[
\left\|
\widetilde{\mathbf h}_{c,m}^{(k)}(z_m)
\right\|^2
\!\right]=
N_t\sigma_{e,m}^{2}(z_m)\\
& =
N_t\sigma_{h,m}^{2}
\left(
1-\rho_m^{2(z_m-1)}
\right).
\end{aligned}
\end{equation}
where $\sigma_{h,m}^{2}$ denotes the average channel power of the $m$th MU. By stacking the channel models of all MUs, the actual channel matrix can be rewritten as follows
\begin{equation}
\mathbf H_{c}^{(k)}
=
\overline{\mathbf H}_{c}^{(k)}(\mathbf Z_k)
+
\widetilde{\mathbf H}_{c}^{(k)}(\mathbf Z_k),
\end{equation}
where $\mathbf Z_k=[z_1,\ldots,z_M]$ is the CSI-AoI state vector of all MUs. The AoI-adjusted available CSI matrix, and the AoI-dependent CSI mismatch matrix are respectively denoted by
\begin{equation}
\overline{\mathbf H}_{c}^{(k)}(\mathbf Z_k)
=
\left[
\rho_1^{z_1-1}\widehat{\mathbf h}_{c,1}^{(k)}(z_1),
\ldots,
\rho_M^{z_M-1}\widehat{\mathbf h}_{c,M}^{(k)}(z_M)
\right]^T,
\end{equation}
\vspace{-8pt} 
\begin{equation}
\widetilde{\mathbf H}_{c}^{(k)}(\mathbf Z_k)
=
\left[
\widetilde{\mathbf h}_{c,1}^{(k)}(z_1),
\ldots,
\widetilde{\mathbf h}_{c,M}^{(k)}(z_M)
\right]^T,
\end{equation}
Then, the communication signal received by the MUs in block $k$, denoted by 
$\mathbf y_{c}^{(k)}\in \mathbb{C}^{M\times n}$, can be expressed as follows
\begin{equation}
\begin{aligned}
\mathbf y_{c}^{(k)}&\!\!
=\!\!\mathbf H_{c}^{(k)}\!\mathbf {{X}}\!(\boldsymbol{\beta})\!+\!\mathbf n_{c}^{(k)} 
\!\!=\!\! \big(\overline{\mathbf H}_{c}^{(k)}\!(\mathbf Z_k)\!\!+\!\!\widetilde{\mathbf H}_{c}^{(k)}\!(\mathbf Z_k)\big)\!\mathbf {{X}}(\boldsymbol{\beta}) \!\!+\!\! \mathbf n_{c}^{(k)} \\
&\!\!=\!\!\overline{\mathbf H}_{c}^{(k)}\!(\mathbf Z_k)\mathbf{W}_{\mathrm c}\!\mathbf{P}_{\mathrm c}\!(\boldsymbol{\beta})\!\mathbf{S}_{\mathrm c}\!\!+\!\!\overline{\mathbf H}_{c}^{(k)}\!\!(\mathbf Z_k)\!\mathbf{W}_{\mathrm s}\!\mathbf{P}_{\mathrm s}\!(\boldsymbol{\beta})\!\mathbf{S}_{\mathrm s}\!\!+\!\! \mathbf n_{c}^{(k)}\\
&~\!+\!\widetilde{\mathbf H}_{c}^{(k)}\!(\mathbf Z_k)\!\mathbf{W}_{\mathrm c}\mathbf{P}_{\mathrm c}\!(\boldsymbol{\beta})\!\mathbf{S}_{\mathrm c}\!\!+\!\!\widetilde{\mathbf H}_{c}^{(k)}\!(\mathbf Z_k)\!\mathbf{W}_{\mathrm s}\!\mathbf{P}_{\mathrm s}\!(\boldsymbol{\beta})\!\mathbf{S}_{\mathrm s},
\end{aligned}
\end{equation}
where $\mathbf n_{c}^{k}\in \mathbb{C}^{M\times n}$ denotes the AWGN for all targets. Let $\mathbf y_{c,m}^{(k)}$ be the $m$th row of the matrix $\mathbf y_{c}^{(k)}$, representing the received ISAC signal for the $m$th MU, which is given as follows
\begin{equation}
\mathbf y_{c,m}^{(k)}=\sqrt{\beta_m\!P_{tot,m}}\rho_m^{z_m-1}\widehat{\mathbf h}_{c,m}^{(k)}(z_m)\mathbf w_{c,m}^{(k)}\mathbf s_{c,m}^{(k)}
+{\Omega}_{m}^{(k)},
\end{equation}
where ${\Omega}_{m}^{(k)}$ is the effective additive noise defined as follows
\begin{equation}
\begin{aligned}
\Omega_{m}^{(k)}
=&\sum_{\substack{i=0 \\ i \neq m}}^M
\sqrt{\beta_i P_{tot,i}}\rho_i^{z_i-1}\widehat{\mathbf h}_{c,i}^{(k)}(z_i)\mathbf w_{c,i}^{(k)}\mathbf s_{c,i}^{(k)} \\
&+\rho_m^{z_m-1}\widehat{\mathbf h}_{c,m}^{(k)}(z_m)\mathbf{W}_{\mathrm s}\mathbf{P}_{\mathrm s}(\boldsymbol{\beta})\mathbf{S}_{\mathrm s} + n_{c,m}^{(k)} \\
&+\mathbf{\tilde{h}}_{c,m}^{(k)}\mathbf{W}_{\mathrm c}\mathbf{P}_{\mathrm c}(\boldsymbol{\beta})\mathbf{S}_{\mathrm c}
+\mathbf{\tilde{h}}_{c,m}^{(k)}\mathbf{W}_{\mathrm s}\mathbf{P}_{\mathrm s}(\boldsymbol{\beta})\mathbf{S}_{\mathrm s},
\end{aligned}
\end{equation}

Accordingly, the signal-to-noise ratio (SNR) of the $m$th MU under CSI-AoI state $z_m$ is given as follows
\begin{equation}
\gamma_m(\!z_m,\eta_m,\beta_m\!)
\!=\!
\frac{
\beta_m\!P_{tot,m}\!
\mathbb{E}\!
\left[
\left|
\rho_m^{z_m\!-\!1}
\!\widehat{\mathbf h}_{c,m}^{(k)}(z_m)
\!\mathbf w_{c,m}^{(k)}
\right|^2
\!\right]
}{
\mathbb{E}
\left[
\left|
\Omega_m^{(k)}(z_m,\eta_m,\beta_m)
\right|^2
\right]
},
\end{equation}

Based on the AoI-dependent SNR, the achievable rate of the $m$th MU is given as follows
\begin{equation}
R_m(z_m,\eta_m,\beta_m)
=
\log_2
\left(
1+\gamma_m(z_m,\eta_m,\beta_m)
\right).
\end{equation}

Under FBC, the corresponding decoding error probability can be approximated as follows
\begin{equation}
\epsilon_m(z_m,\eta_m,\beta_m)\approx Q\left(\frac{R_m(z_m,\eta_m,\beta_m)-r_m}
{\sqrt{V_m(z_m,\eta_m,\beta_m)/n}}
\right),
\end{equation}
where $r_m\!=\!\log_2(W_m)/n$ denotes the coding rate, and
$V_m(z_m,\eta_m,\beta_m)$ is the channel dispersion given as follows
\begin{equation}
V_m(z_m,\eta_m,\beta_m)=\left[1-\frac{1}{\left(1+\gamma_m(z_m,\eta_m,\beta_m)\right)^2
}\right].
\end{equation}

\subsection{CSI-AoI Effective Capacity Maximization}

Based on the AoI-dependent rate and decoding error probability, the service process of the $m$th MU in block $k$ is defined as follows
\begin{equation}
S_{m,k}(z_m,\eta_m,\beta_m)
\!\!=\!\!
\begin{cases}
\log_2(W_m), & \!1\!-\!\epsilon_m(z_m,\eta_m,\beta_m),\\
0, & \!\epsilon_m(z_m,\eta_m,\beta_m).
\end{cases}
\end{equation}
where $S_{m,k}(z_m,\eta_m,\beta_m)$ indicates that $\log_2(W_m)$ bits of service are delivered when the packet is successfully decoded, while no effective service is delivered when decoding fails.

For a given CSI-AoI state $Z_{m,k}=z_m$, the moment generating function of the service process is given as follows
\begin{equation}
\begin{aligned}
&\phi_m(\theta_{m}\!\mid\! z_m)
\!=\!\mathbb{E}\left[
    e^{-\theta_{m}S_{m,k}}
    \mid Z_{m,k}=z_m
\!\right] \\
&=\!\epsilon_m\!(z_m,\eta_m,\beta_m \!)
\!+\! \left[1\!-\!\epsilon_m(z_m,\eta_m,\beta_m)\right]
\!e^{-\theta_{m}\!\log_2(W_m)}.
\end{aligned}
\end{equation}
where $\theta_{m}$ denotes the statistical QoS exponent associated with the communication service process. 

Since the CSI-AoI state evolves as a Markov chain, we first define the
Markovian CSI-AoI effective capacity. For a truncated state space
$\mathcal Z_m=\{1,2,\ldots,Z_{\max}\}$, the transition matrix is expressed as follows
\begin{equation}
\mathbf P_m =
\begin{bmatrix}
q_m & 1-q_m & 0 & \cdots & 0 \\
q_m & 0 & 1-q_m & \cdots & 0 \\
q_m & 0 & 0 & \ddots & 0 \\
\vdots & \vdots & \vdots & \ddots & 1-q_m \\
q_m & 0 & 0 & \cdots & 1-q_m
\end{bmatrix},
\end{equation}
where $[\mathbf P_m]_{i,j}=\Pr(Z_{m,k+1}=j|Z_{m,k}=i)$. The last state
represents CSI-AoI values no smaller than $Z_{\max}$. Define the diagonal service matrix as follows
\begin{equation}
\boldsymbol{\Phi}_m(\theta_{m})
=
\mathrm{diag}
\left(
\phi_m(\theta_{m}|1),
\ldots,
\phi_m(\theta_{m}|Z_{\max})
\right).
\end{equation}

Then, the Markovian CSI-AoI effective capacity, denoted by $EC_m^{\mathrm {Markov}}$, can be given as follows
\begin{equation}
EC_m^{\mathrm {Markov}}
=
-\frac{1}{\theta_{m}n}
\log\left \{ \operatorname{spr}
\left(
\mathbf P_m
\boldsymbol{\Phi}_m(\theta_{\mathrm m})
\right) \right \} 
,
\end{equation}
where $\operatorname{spr}(\cdot)$ denotes the spectral radius. 
The Markovian effective capacity provides a rigorous characterization of the CSI-AoI-dependent QoS performance. However, directly using Eq.~(41) is computationally costly, since we need to compute the spectral radius of a $Z_{\max}\times Z_{\max}$ matrix for each candidate pair $(\eta_m,\beta_m)$. 
Thus, the steady-state approximation in Eq.~(17) is adopted for tractable optimization. The low-complexity CSI-AoI effective capacity, denoted by $EC_m^{\mathrm{AoI}}$, can be approximated as follows
\begin{equation}
\begin{aligned}
EC_m^{\mathrm {AoI}}
\!=\!
&-\frac{1}{\theta_{m}n}
\log
\sum_{z=1}^{\infty}
q_m(1-q_m)^{z\!-\!1}
\Big[
\epsilon_m(z, \eta_m,\beta_m) \\
&+
\left(1-\epsilon_m(z, \eta_m,\beta_m)\right)
e^{-\theta_{m}\log_2(W_m)}
\Big].
\end{aligned}
\end{equation}
By using Eq.~(23), the $EC_m^{\mathrm {AoI}}$ can be rewritten as follows
\begin{equation}
\begin{aligned}
EC&_m^{\mathrm {AoI}}
=
-\frac{1}{\theta_m n}
\log
\sum_{z=1}^{\infty}
\left(\!1\!-\!e^{-\theta_{AoI,m}}\!\right)
e^{-\theta_{AoI,m}(z\!-\!1)}
\\
&
\Big[\!
\epsilon_m(\!z,\!\eta_m,\!\beta_m\!)
\!+\!
\left(\!
1\!-\!\epsilon_m(\!z,\!\eta_m,\!\beta_m\!)
\!\right)
\!e^{-\!\theta_m\!\log_2(W_m)}
\!\Big].
\end{aligned}
\end{equation}

The sensing-communication power split creates an inherent tradeoff. Increasing $\beta_m$ allocates more power to communication but leaves less power for sensing, which reduces the CSI-refresh probability and accelerates CSI aging. We therefore optimize the sensing threshold and power-allocation factor to maximize the CSI-AoI effective capacity as follows
\begin{subequations}
\begin{align}
\mathbf{P1}:\quad
\max_{\eta_m,\beta_m}\quad
& EC_m^{\mathrm {AoI}}
(\theta_{m},\theta_{\mathrm{AoI},m},\eta_m,\beta_m) \\
\mathrm{s.t.}\quad
& C1:\ 0<\beta_m<1,\\
& C2:\ P_{\mathrm D,m}(\eta_m,\beta_m)\geq \xi_m.
\end{align}
\end{subequations}
where $\xi_m$ denotes the minimum required detection probability.

\section{Performance Evaluation}\label{sec:results}
In this section, we provide numerical results to verify and evaluate the proposed detection-driven CSI-AoI effective capacity framework. Unless otherwise specified, we set $\pi_m=1$, $n=200$, $\tau=2$, $\sigma_s^2=1$, and $N_t=4$. The detection thresholds are set as $\eta_m\in\{15,18,21\}$, and the channel aging coefficients are set as $\rho_m\in\{0.6,0.8,0.9,0.95\}$. For the baseline comparison, the total transmit power $P_{{\rm tot},m}$ is varied from $5$ dB to $35$ dB.

\begin{figure}[t]
    \centering
    \includegraphics[scale=0.65, trim=0pt 0pt 0pt 10pt, clip]{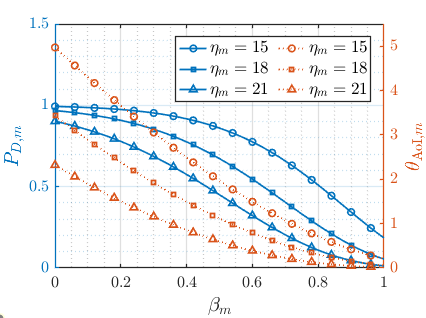}
    	\vspace{-8pt}
    \caption{Detection probability and CSI-AoI QoS exponent versus the power allocation factor $\beta_m$ under different detection thresholds $\eta_m$.}
     \vspace{-8pt}
    \label{fig:pd_beta}
\end{figure}

\begin{figure}[t]
    \centering
    \includegraphics[scale=0.65,trim=0pt 0pt 0pt 10pt, clip]{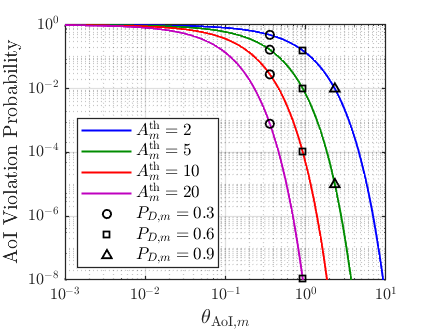}
    	\vspace{-8pt}
    \caption{CSI-AoI violation probability versus the CSI-AoI QoS exponent $\theta_{{\rm AoI},m}$ under different AoI thresholds $A_m^{\rm th}$ and detection probabilities $P_{D,m}$.}
    \vspace{-12pt}
    \label{fig:aoi_violation}
\end{figure}

\begin{figure}[t]
    \centering
    \includegraphics[scale=0.6,trim=0pt 0pt 0pt 15pt, clip]{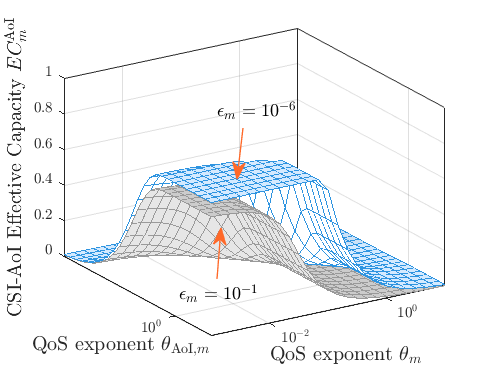}
    \vspace{-8pt}
    \caption{Effective capacity versus the CSI-AoI QoS exponent $\theta_{{\rm AoI},m}$ and the delay-QoS exponent $\theta_{m}$ under different decoding error probabilities $\epsilon_m$.}
\vspace{-10pt}
    \label{fig:ec_aoi_delay}
\end{figure}

\begin{figure}[t]
    \centering
    \includegraphics[scale=0.65,trim=0pt 0pt 0pt 15pt, clip]{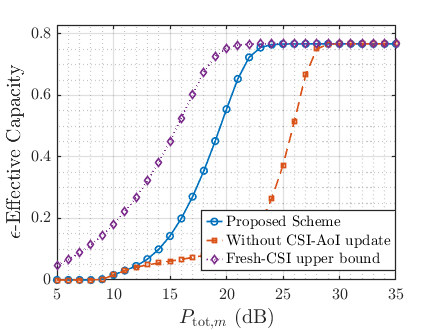}
    \vspace{-8pt}
    \caption{Effective capacity versus the total transmit power $P_{{\rm tot},m}$ under different CSI freshness schemes.}
\vspace{-10pt}
    \label{fig:ec_baseline}
\end{figure}

Fig.~\ref{fig:pd_beta} plots the detection probability $P_{D,m}$ and the CSI-AoI QoS exponent $\theta_{{\rm AoI},m}$ versus the power allocation factor $\beta_m$. It can be observed that both $P_{D,m}$ and $\theta_{{\rm AoI},m}$ decrease as $\beta_m$ increases. This is because a larger $\beta_m$ allocates more power to communication and less power to sensing, which weakens the radar echo and reduces the detection probability. Moreover, a larger detection threshold $\eta_m$ leads to a smaller $P_{D,m}$. Since $\theta_{{\rm AoI},m}=-\log(1-\pi_mP_{D,m})$, the CSI-AoI QoS exponent follows the same decreasing trend.

Fig.~\ref{fig:aoi_violation} shows the CSI-AoI violation probability versus $\theta_{{\rm AoI},m}$. The violation probability decreases as $\theta_{{\rm AoI},m}$ increases, which verifies the exponential decay relationship $\Pr\{Z_m>A_m^{\rm th}\}=e^{-\theta_{{\rm AoI},m}A_m^{\rm th}}$. In addition, a larger AoI threshold $A_m^{\rm th}$ results in a lower violation probability. The markers correspond to the CSI-AoI QoS exponents obtained from different detection probabilities, showing that a larger detection probability reduces the probability of using outdated CSI.

Fig.~\ref{fig:ec_aoi_delay} plots the effective capacity versus $\theta_{{\rm AoI},m}$ and $\theta_{m}$ under different decoding error probabilities. It can be seen that the effective capacity is larger when the decoding error probability is smaller. This is because a smaller $\epsilon_m$ improves the successful service probability in the finite blocklength regime. In addition, the effective capacity is affected by both CSI freshness and delay-QoS requirements, which shows the coupled impact of sensing reliability, CSI aging, and finite-blocklength decoding reliability on the sustainable service rate.

Fig.~\ref{fig:ec_baseline} compares the effective capacity under different CSI freshness schemes. The fresh-CSI upper bound achieves the best performance since fresh CSI is always available. The baseline without CSI-AoI updates performs worse in the low-to-medium power region because it does not capture the detection-driven CSI aging effect. In contrast, the proposed scheme incorporates CSI-AoI into the service process and achieves a clear gain over the without-AoI baseline. As $P_{{\rm tot},m}$ increases, the proposed scheme gradually approaches the fresh-CSI upper bound, which shows that improved sensing and transmission reliability can reduce the performance loss caused by outdated CSI. 

These results reveal that there is a fundamental tradeoff between CSI freshness and communication efficiency, and the optimal operating point depends on both sensing reliability and QoS requirements.

\section{Conclusion}\label{sec:conclusion}
We have developed a detection-driven CSI-AoI effective capacity framework for ISAC systems in the finite blocklength regime. 
In particular, we have established a detection-driven CSI update model, derived the CSI-AoI evolution, and developed an AoI-dependent CSI mismatch model. 
We have also derived the Markovian CSI-AoI effective capacity and obtained a low-complexity approximation using the steady-state CSI-AoI distribution. 
Numerical results have validated the proposed framework and shown that detection reliability, CSI aging, and decoding reliability jointly affect the sustainable service rate.

	\footnotesize

\bibliographystyle{IEEEtran}
\bibliography{ISAC_QoS}
\end{document}